%% file: arXiv.tex
\documentclass[letterpaper]{article} 
\PassOptionsToPackage{table}{xcolor}
\usepackage[preprint]{aaai2027}  
\usepackage[hyphens]{url}  
\usepackage{graphicx} 
\usepackage{natbib}  
\usepackage{caption} 
\usepackage{booktabs} 
\usepackage{amsmath}  
\title{Learning to Make a Machine See: An Open-Ended Approach to Undergraduate Computer Vision Education}

\author{
    Tahiya Chowdhury
}
\affiliations{
    Colby College\\
   Waterville, Maine, USA\\
    tahiya.chowdhury@colby.edu
}

\begin{document}
\maketitle

\begin{abstract}
Developing AI literacy is increasingly important for students across computer science and STEM disciplines, particularly as generative AI changes how students access technical knowledge, write code, and approach computational problem solving. These changes create a need for learning experiences that move beyond reproducing prescribed solutions toward problem formulation, exploration, evaluation, and critical reflection. This experience report presents the design, implementation, and evaluation of an upper-level undergraduate Computer Vision course open to third and fourth year students at a liberal-arts college that combines scaffolded technical activities with open-ended, project-based learning. The course was organized around four mini-projects and an individual final project in which students formulated problems and designed, trained, evaluated, and demonstrated computer vision systems. Peer assessment, public-facing artifacts, technical and societal readings, and responsible use of generative AI supported iterative and reflective learning. To evaluate the course, we adapted established AI literacy frameworks to an upper-level technical context and administered an anonymous retrospective \textit{post--then--pre} survey measuring six constructs: Recognize, Know \& Understand, Use \& Apply, Evaluate, Create, and Navigate Ethically. Paired responses ($N=18$) showed significant gains in self-reported confidence across all six constructs ($p<.001$), while qualitative reflections highlighted the value of open-ended projects, peer learning, and opportunities to connect technical concepts with students' interests and real-world applications. We also identify challenges involving early scaffolding and balancing structure with student autonomy. By providing the course design, assignments, assessment approach, and lessons learned, this work offers a transferable model for instructors seeking to integrate technically rigorous, reflective, and open-ended AI learning into undergraduate computing curricula.
\end{abstract}


\section{Introduction}

The rapid proliferation of generative AI (GenAI) tools has reshaped how students learn, write code, and approach problem-solving. As large language models and code generators lower barriers to implementation, the traditional model of tightly scaffolded, solution-driven assignments becomes less effective for developing deep technical competence and ethical judgment.

We argue that AI-related courses must move beyond scripted exercises toward open-ended, exploratory learning that emphasizes problem framing, iterative design, evaluation trade-offs, and responsible deployment. Inspired by unsupervised learning---where systems discover structure without labeled supervision---we designed an upper-level Computer Vision course around an \emph{unsupervised, open-ended pedagogical model}: rather than being guided to canonical answers, students engage in exploratory project development, iterative refinement, peer critique, and public demonstration, with the instructor as facilitator rather than solution-provider. The design rests on four principles: participatory course design with iterative adaptation; an open-ended individual final project with milestones and a public demonstration; structured asynchronous peer assessment; and generative AI permitted with citation requirements, positioned as an augmentative partner rather than a shortcut.

We report on the design and evaluation of this course at a small liberal arts institution (23 enrolled; 18 respondents), examining self-reported gains across six AI literacy constructs---Recognize, Know and Understand, Use and Apply, Evaluate, Create, and Navigate Ethically---alongside qualitative reflections on peer assessment, generative AI usage, and open-ended projects.

Our contributions are threefold. First, we present a transferable model for open-ended, project-centered AI course design---``unsupervised'' in the pedagogical sense that students frame problems and build solutions without predefined answers, supported by instructor-provided evaluation criteria and reflective checkpoints. To our knowledge, this is among the first experience reports on an undergraduate computer vision course at a liberal-arts institution in the post-GenAI era to combine an AI-literacy instrument mapped to a technical CV curriculum with a Three Minute Thesis--style public demonstration in place of the traditional written report. Second, we map six AI literacy constructs adopted from~\cite{long2020ai, almatrafi2024systematic, ng2021conceptualizing} to the technical and ethical competencies our materials target and, using a retrospective pre--post design, present item- and construct-level evidence of gains across all constructs. Third, we offer practical guidance for integrating generative AI so that it augments engagement, debugging, and conceptual clarification without displacing problem formulation, evaluation, or ethical reasoning.

\section{Background and Related Work}

\subsection{Open-Ended Learning in Computing Education}
Open-ended learning environments support authentic problem solving and deeper conceptual engagement in computing education. Blikstein~\cite{blikstein2011using} showed that unscripted programming tasks surface patterns of student learning that structured assignments obscure, and Grover et al.~\cite{grover2018openended} found that open-ended projects let students demonstrate diverse computational constructs and creative approaches. Studio-based, critique-oriented pedagogies extend this with iterative refinement, peer comparison, and public presentation as mechanisms for design judgment~\cite{hundhausen2013studio}. Our course brings these ideas to computer vision, emphasizing exploratory workflows over tightly scripted pipelines.

\subsection{Peer Assessment and Reflective Learning}
Peer review cultivates evaluative judgment and metacognitive awareness~\cite{topping1998peer}. Formative assessment enhances self-regulated learning by making criteria explicit so students internalize standards of quality~\cite{nicol2006formative}, and recent work highlights the ``internal feedback'' generated when students compare their work with peers~\cite{nicol2014guiding, nicol2022internal}. In computing, structured critique promotes conceptual understanding and iterative refinement~\cite{hundhausen2013studio}. We build on this by using structured evaluation prompts within an open-ended project environment, positioning peer review as a reflective intervention rather than purely evaluative grading.

\subsection{AI Literacy Measures}
AI literacy frameworks emphasize competencies beyond technical implementation. Long and Magerko~\cite{long2020ai} frame AI literacy as recognition, understanding, evaluation, and ethical awareness, while Ng et al.~\cite{ng2021conceptualizing} and Almatrafi et al.~\cite{almatrafi2024systematic} synthesize it into constructs spanning knowing, applying, evaluating, creating, and navigating ethical implications. These inform our instrument and learning outcomes. Rather than adopt an instrument verbatim, we refined items to the technical scope of the course (e.g., image representation, feature extraction, model evaluation, transfer learning). Consistent with Responsible AI scholarship~\cite{mitchell2019modelcards, bender2021dangers}, we embed ethical evaluation, bias awareness, and deployment trade-offs within project work rather than as a standalone module.

\subsection{Generative AI and Pedagogical Implications}
LLMs pose a dual mandate for computing education: leveraging their scaffolding while mitigating cognitive offloading. GenAI tools can scaffold code explanation and error diagnosis~\cite{10.1145/3545945.3569785, 10.1145/3544548.3580919}, yet novice over-reliance can inhibit robust mental models, producing an ``illusion of competence''~\cite{10.1145/3568813.3600138}. Emerging work therefore argues for shifting focus from code synthesis to critical evaluation of AI outputs~\cite{10.1145/3624720, 10.1145/3545945.3569759}. We operationalize this by framing generative AI as an ``augmentative partner''~\cite{10.1145/3623762.3633499} with citation and verification protocols, so students engage in higher-order reasoning rather than passive consumption of AI-generated output.

\section{Methodology}


\subsection{Course Context}
This study took place at a small liberal arts college in the Northeastern United States, where the course is offered as an upper-level elective for third- and fourth-year CS and Data Science majors, both as a standalone computer vision course and within a CS major with an AI focus. Prerequisites are data structures (CS2 equivalent), linear algebra, and calculus. With minor changes to the scaffolding, we believe that the course could be adapted for other STEM majors, minors, or graduate students at other institutions.

\subsection{Course Description}

The course covers foundational concepts for making computers ``see''---edge, corner, and feature detection and matching---and applies them to tasks such as object detection, image classification, and segmentation, using PyTorch, OpenCV, and the standard Python scientific stack (numpy, pandas, scikit-learn). It was offered in the Fall (September--December) as a 4-credit, 13-week course meeting three times weekly for 50 minutes. Enrollment was capped at 25; 23 students enrolled and all completed the course. The instructor, an early-career CS faculty member with 4+ years of undergraduate teaching experience, was assisted by one teaching assistant for grading.

\subsection{Learning Outcomes}
This course emphasizes both technical and societal understanding. By the end, we expect students will:
\begin{itemize}
    \item design, build, and evaluate computer vision systems from both technical and human-centered perspectives;
    \item gain hands-on experience training vision models on real-world image and video data under application-specific constraints;
    \item apply foundational techniques (segmentation, classification, tracking) while critically examining their societal implications in fields such as health, robotics, and accessibility;
    \item collaborate to prototype human-in-the-loop solutions and weigh trade-offs among accuracy, interpretability, usability, and ethical responsibility.
\end{itemize}

\begin{table*}[t!]
\rowcolors{2}{gray!15}{white}
\centering
\small
\caption{Week-by-week structure of the course}
\label{tab:course_schedule}
\begin{tabular}{p{0.04\linewidth} | p{0.55\linewidth} | p{0.32\linewidth}}
\hline
\textbf{Week} & \textbf{Topics} & \textbf{Deliverables} \\
\hline

1 &
What is vision; Vision task taxonomy; Vision system for humans and machine &
 \\

2 &
Pixels, optics, cameras; image coordinate systems; filters and convolution  &
Reading Assignment 1, Quiz 1\\

3 &
Edge and corner detection; spatial and temporal filtering; filter banks &
Mini Project 1\\

4 &
Feature extraction and matching; keypoints detection; panorama stitching &
Final Project proposal, Quiz 2\\

5 &
Interpolation and optimization; classical machine learning; supervised learning &
Reading Assignment 2\\

6 &
Model evaluation; Performance metrics; train/validation/test splits  &
Mini Project 2\\

7 &
Neural networks; Deep Learning, Activation function and hyperparameters &
Project Milestone 1, Quiz 3 \\

8 &
Gradient descent; backpropagation &
Reading Assignment 3\\

9 & Convolutional Neural Network, Representation learning; Transfer Learning &
Mini Project 3, Quiz 4\\

10 &
Object detection; Image recognition and segmentation; 
Generative models &
Reading Assignment 4, Project Milestone 2\\

11 &
Diffusion \& Vision-Language Models;
Model Compression \& Deployment &
Mini-Project 4, Quiz 5\\

12 &
Project workshops &
Final Exam, Reading Assignment 5\\

13 &
Project workshops; Final Project Demonstration &
Final Project Submission\\

\hline
\end{tabular}
\end{table*}
\subsection{Assessment and Management}
The final grade for the course is composed of: Mini-Projects (25\%), Quizzes (15\%), Participation (10\%), Peer Assessment (5\%), Final Exam (15\%), and a Final Individual Project (30\%). This course follows a project-based design with emphasis on hands-on problem solving which is reflected in the assessment criteria. The mini-projects are designed to provide implementation experience and assess students' learning for each of the five major learning modules of this course and can be submitted as a team of two. The final project, on the other hand, is an individual project that required open-ended, self-directed learning and is a central expected outcome of this course.

We used Moodle for course management  and Google Classroom for project submission, the latter for its Google Drive integration, which simplified feedback on student notebooks and grading large project videos.


\subsection{Course Design: A Participatory Approach}


As Computer Vision is a broad topic with AI with rapid advancements happening in recent years, one challenge we experienced at the course design stage is to define the scope of the course. \textit{Which topics should be covered in this course? How do we balance the foundational concepts with adequate applied hands-on experience to ensure students learn both the technical and ethical components?} While existing computer vision courses offered at other liberal arts settings use interdisciplinarity and project based learning~\cite{eaton2017teaching, lafer2009vision, 10.1145/3159450.3159537} to define course narrative around strong conceptual grounding, modern state-of-the-art techniques can be under-emphasized in such settings, leaving students with limited experience with practical development, career skill development, and communication for career success. On the other hand, strong foundation in classical computer vision techniques are valuable for long term success in a fast moving field.


To address this, we adopted a participatory course design framework~\cite{randolph2024participatory}, surveying students in the first class. The cohort was largely graduating fourth-years applying for entry-level roles (87\%), with strong interest in real-world applications and case studies (87\%) and hands-on programming (73\%); career readiness and practical skills were the top-rated motivation for enrolling (78.3\%). Students also expressed interest in modern deep learning architectures, their limits, and responsible development. We used these responses to prioritize topics and activities for the cohort (see Table~\ref{tab:course_schedule}).

\subsection{Reading Assignments and Writing Reflections}

Course topics span five modules, each paired with a reading of 2--4 papers; students choose two and write a one-page reflection guided by prompts about the paper's claims, evidence, and whether they find it convincing. Reflections are graded for completion with light review rather than a rigid rubric: in prior offerings students engaged more when the format was open (``I liked the reading assignments\ldots without the pressure of it having to be a certain way''), and the task helped them connect course concepts to real-world use. These grades count toward participation.


\begin{table*}[t!]
\rowcolors{2}{gray!15}{white}
\centering
\small
\caption{Week-by-week project and reading plan for the course}
\label{tab:project_reading_plan}
\begin{tabular}{p{0.06\linewidth} | p{0.30\linewidth} | p{0.48\linewidth}}
\hline
\textbf{Week} & \textbf{Projects} & \textbf{Readings} \\
\hline

1-2 & P1: Learning to manipulate images & A Closer Look at an AI System~\cite{crawford2018anatomy} \\

3-4 & P2: Creating a Panorama & How does a machine group visually similar images?~\cite{chen, guo2025detectorfree, berton2025megaloc, lowe2004sift} \\

5-6 & P3: Learning to make a machine see & Evaluating automated system in decision making~\cite{kapoor2022leakage, demvsar2006statistical, rudin2019stop} \\

7-9 & P4: Learning \textit{Deep} to make a machine see better & How to align (or not to align) human and machine vision~\cite{buolamwini2018gender, chen2020simclr, koch2015siamese, shan2023glaze, li2023eyes} \\

10-11 & Final Personal Project & The future of AI, human, and nature~\cite{narayanan2023ainormalblog, 10.1145/3630106.3658542, 10.1145/3715275.3732007, messeri2024artificial, dodge2022measuring}\\

\hline
\end{tabular}
\end{table*}

\subsection{Projects} 

The course is designed around four mini-projects and one final project to provide hands on learning experience for students. The four mini-projects are based on the topics covered up to Week 9 and facilitate project based learning. The final project enables students to extend the hands-on experience from project 1-4 in more applied setting by combining topics from Week 10-11 via a self-directed independent project. We list the project titles in Table~\ref{tab:project_reading_plan} along with corresponding readings. The readings were intentionally chosen to best match the topics of the lecture and projects that week so that students can gather additional understanding on how the concepts they learned are used in broader research and applied context through the readings.

Reflecting students' career-preparation goals, deliverables emphasized documentation and communication. In place of the traditional written report---and given the rise of AI writing and coding assistants---students submitted a 5--7 minute screen-recorded walkthrough narrated ``think-aloud,'' alongside a code repository. Grades were assigned based on their ability to describe the code's workflow, interpret results, produce supporting visualizations, and explain unexpected behavior. For Projects~3 and~4, we provided 15--20 exploratory questions from which students selected 7--10 to investigate and answer with visual evidence in their walkthrough.

\subsection{Final Project: Three Minute Demonstration} To ensure students get the opportunity to ideate, revise, and implement the final project on a topic related to their personal interest, they worked on it for nearly 10 weeks of the fall semester. The deliverables were broken into several intermediate milestones (project proposal, revised proposal, two work-in-progress submissions, final submission). As career readiness was a core theme for this course and student cohort (demonstrated in the pre-survey), the final submission was broken into two components: a public presentation and project submission. Final presentations were structured in the style of the Three Minute Thesis (3MT)~\cite{threeMinuteThesis}, a widely adopted format internationally for research communication across universities. This required students to communicate the motivation, approach, and implications of their work to future employers and a general audience concisely.

For final project submission, students submitted a video walk through, GitHub repository containing code, final version of their project proposal (or report), and a public dissemination (a linkedin post, a HuggingFace model, or a pip installable library). We also ensured students made steady progress towards the final project throughout the semester by leveraging the last 10-15 minutes of class time as project workshop session to help students who were working on similar projects to get feedback from each other and the instructor and iterating on their solution.

\subsection{Lectures}
Each session paired a short lecture on the week's concepts with in-class activities: quizzes, project-workshop time, and in-person feedback on final projects (see Table~\ref{tab:course_schedule} for the weekly structure). We used~\cite{foundationsCVbook} as a freely available textbook, supplemented by publicly available browser based visualizations for abstract concepts such as backpropagation, gradient descent, and convolution.


\subsection{Peer Review for Project Feedback}

A significant challenge for us towards Week 10 and 11 was mentoring students' final projects and providing substantial feedback to meaningfully improve its quality. The projects came from heterogeneous topics and many students needed brainstorming support for development and debugging. A total seven topical themes emerged from an informal analysis of 23 student projects. To leverage getting feedback from the peers working on similar topics, we assigned Project Milestone 2 to be reviewed by peer classmates who were working on similar projects to provide feedback for improvement. 

This peer review process was modeled after peer review conducted in academic paper publication. Each reviewer had to review at least 1 (maximum 2) projects to receive the peer assessment grade. Peers reviewed the projects in the following categories: Creativity and Potential, Technical Scope, Problem Solving Impact, Communication and Engagement and rated them at three levels: Developing, Adequate, and Sophisticated. Reviewers could also provide specific feedback on strengths of the project, areas for improvement, clarity suggestion, and technical feedback. All peer reviewers received instructions that specifically asked to leave constructive feedback and use the opportunity to learn from other similar projects to improve their own work. We used the same feedback criteria to assess the final project demonstrations as well. The full Peer Review Instruction and rubric details are in the supplementary materials. 

\subsection{Quizzes and Final Exam}
At the end of each of the five modules, students took a 10--15 minute quiz. To encourage open-ended problem solving, questions were framed in real-world contexts (e.g., selecting a cross-validation strategy for a highly imbalanced fraud-detection dataset). Although students initially found the time-constrained, scenario-based format challenging, their mid- and end-of-semester comments indicated they valued it for connecting concepts to practice.

\textbf{Pre-Quiz Peer Learning.} A mid-semester pulse survey revealed that students struggled to compare computer vision and learning methods and select appropriate ones for their work. Before each of the last three quizzes, we ran a 10--15 minute ``Think--Group--Share'' activity in which groups of three took on roles---explainer (summarizes a concept), novice (asks why/how questions), and connector (links new topics to prior ones)---to build and relate conceptual understanding. Grounded in Peer Instruction and Think--Pair--Share research~\cite{mazur1997peer, tullis2020does, vickrey2015based, rao2000peer}, the activity supported peer learning, community building, and communication. Students' comments about these sessions were positive, and average quiz scores rose from $7.2$ to $9.5$ out of 10 between the quizzes before and after its introduction. Because quiz content varied across the term and the course included no controlled comparison, we report this as a descriptive trend rather than an effect of the activity.

The final exam was an hour-long extended quiz in which students applied concepts holistically to a single real-world scenario (e.g., using on-device computer vision on disaster-response drones to detect survivors, assess damage, and segment debris after a hurricane).

\section{Data}

In the final week of the course, we administered an anonymous survey for students to self-reflect on their competence before and after the course. It collected no individually identifiable information; students were informed of its purpose and could opt out (18 of 23 enrolled students responded and consented). The data were used for course evaluation and improvement.

\subsection{AI Literacy Instrument for Computer Vision}

Because the course targets AI-related learning outcomes, we adapted existing AI literacy frameworks~\cite{ng2021conceptualizing, almatrafi2024systematic}---which conceptualize AI literacy as multi-dimensional competencies spanning recognizing AI systems, understanding core concepts, applying and evaluating models, and reflecting on ethical implications---into six constructs: Recognize, Know and Understand, Use \& Apply, Evaluate, Create, and Navigate Ethically. Rather than adopt an instrument verbatim, we refined items to the technical scope of the course (e.g., image representation, feature extraction, model training and evaluation) and the competencies students developed through mini-projects, the semester-long personal project, and peer learning. The instrument emphasizes self-efficacy and perceived competence rather than factual recall alone, as self-efficacy indicates students' preparedness to engage with AI beyond a single course~\cite{bandura1997self}. 

\subsection{Study Design}
We used a retrospective \textit{post--then--pre} design~\cite{howard1979internal} for two reasons. First, it accommodates the absence of a true pre-course baseline and mitigates response-shift bias, whereby novices overestimate their initial ability given limited domain understanding (the Dunning--Kruger effect~\cite{dunning2011dunning}), which can otherwise cause conventional pre--post self-assessments to \emph{underestimate} gains. Second, given the small class ($N=23$, 18 respondents), a within-subject design lets each student serve as their own reference point, improving sensitivity relative to between-group comparisons. Students rated each item for the beginning of the semester (BEFORE) and the final week (NOW) on a 5-point scale (1 = No ability to 5 = Very confident ability).

Of the 23 enrolled, 18 students responded: 67\% male and 33\% female ($n=6$); 88.9\% CS majors and the remainder data science majors. For 44.4\%, this was their first experience with ML and CV.

\begin{figure}[t!]
\centering
    \includegraphics[width=.49\textwidth]{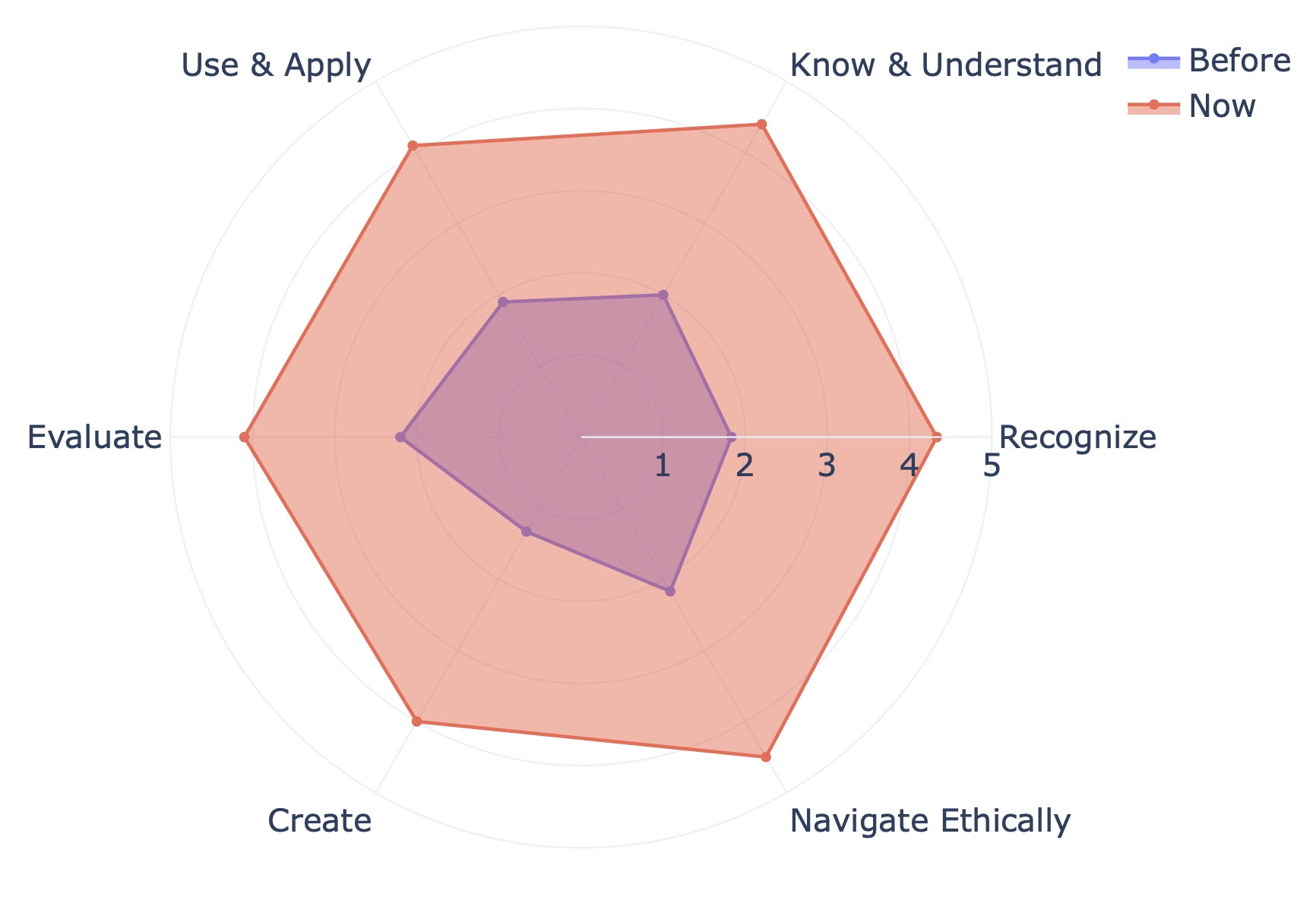}
    \caption{Radar plot showing median self-reported ability on the six AI literacy constructs, before taking the course and after (now), on a 5-point scale (1 = no ability, 5 = very confident). We observed in all six constructs an upward shift with largest raw median change in Create (ability to design and build a CV workflow end-to-end).}
    \label{fig:Before_Now_radar_plot}
    \vspace{-8pt}
\end{figure}

\section{Analysis and Results}

\subsection{Research Questions}

Based on our course design and learning goals, we investigated the following research questions:

\begin{itemize}
    \item \textbf{RQ1.} Do students report significant gains across the six AI literacy constructs: \textit{Recognize}, \textit{Know \& Understand}, \textit{Use \& Apply}, \textit{Evaluate}, \textit{Create}, and \textit{Navigate Ethically}?
    
    \item \textbf{RQ2.} Which constructs exhibit the largest self-reported gains?
    
    \item \textbf{RQ3.} Do normalized self-reported gains differ by subgroup: 
    (a) gender (Male vs.\ Female), 
    (b) prior ML/CV experience (Yes vs.\ No), and 
    (c) major (CS vs.\ non-CS)? \footnote{We note that the major comparison is underpowered (non-CS $n=2$) and is interpreted only descriptively.}
    
    \item \textbf{RQ4.} What themes emerge from open-ended responses regarding  peer review experiences and Generative AI usage by students?
\end{itemize}

\subsection{Quantitative Analysis}

For each respondent we averaged their item ratings within a construct to form a construct score; Table~\ref{tab:construct_gains} reports the median of these scores across the 18 respondents, with Wilcoxon on the paired before/now difference. Because students rated the same items retrospectively for the start and end of the course, we used Wilcoxon signed-rank tests on paired differences (appropriate for ordinal Likert data at $N=18$), paired Hedges' $g$ (correcting for small-sample bias), and per-student normalized gain, $g_{norm} =(\text{Post}-\text{Pre})/(5-\text{Pre})$. 
Table~\ref{tab:construct_gains} reports construct- and composite-level results (item level in the supplementary material). All six constructs shifted significantly upward (all $p<.001$; $g \approx 1.35$--$2.92$, composite $g \approx 2.13$). At the item level, all 24 items showed significant positive shifts (22 at $p<.001$; 2 at $p=.001$; $g \approx 1.09$--$3.22$). By normalized gain, the largest normalized gains were in \textit{Recognize} ($0.73$) and \textit{Know \& Understand} ($0.71$). Raw median change instead ranks Create highest, as it began from the lowest baseline (median $1.33$); we report normalized gain as the primary metric for RQ2 because it adjusts for differing starting levels. We interpret these as large \emph{self-reported} gains in confidence and self-efficacy (see Figure~\ref{fig:Before_Now_radar_plot}) rather than direct measures of performance: retrospective post-then-pre designs reduce response-shift bias but can also inflate apparent gains, so the effect-size magnitudes should be read with caution.

\begin{table}[t!]
\centering
\small
\caption{Construct-level retrospective Pre–Post gains  ($N=18$). Values are medians across the 18 respondents of each respondent's mean item rating within the construct; item-level values (in supplementary) are per-item medians. $p$: Wilcoxon signed-rank; $g$: paired Hedges' g; Norm.: mean normalized gain. The complete 24-item instrument, with construct mappings, is provided in the supplementary material (Table 2) which also reports full item-level results.}
\label{tab:construct_gains}
\begin{tabular}{lccccc}
\toprule
\textbf{Construct} & \textbf{Pre} & \textbf{Post} & \textbf{$p$} & \textbf{$g$} & \textbf{Norm.}\\
\midrule
Recognize          & 1.83 & 4.33 & $<.001$ & 2.92 & 0.73\\
Know \& Understand  & 2.00 & 4.40 & $<.001$ & 1.80 & 0.71\\
Use \& Apply        & 1.90 & 4.10 & $<.001$ & 1.80 & 0.66\\
Evaluate           & 2.20 & 4.10 & $<.001$ & 1.70 & 0.61\\
Create             & 1.33 & 4.00 & $<.001$ & 2.47 & 0.65\\
Navigate Ethically & 2.17 & 4.50 & $<.001$ & 1.35 & 0.68\\
\midrule
Overall            & 1.92 & 4.21 & $<.001$ & 2.13 & 0.68\\
\bottomrule
\end{tabular}
\end{table}

\subsubsection{Subgroup Comparisons}
Mann--Whitney $U$ tests on normalized gains (independent samples, unequal group sizes) showed no significant gender differences (all $p>.4$). Students with prior ML/CV experience showed slightly smaller gains on some constructs (\textit{Evaluate}, $p\approx.068$; \textit{Use \& Apply}, $p\approx.091$), consistent with ceiling effects but not significant at $\alpha=.05$. The CS vs.\ non-CS comparison was underpowered (non-CS $n=2$) and is descriptive only. Overall, gains were broadly consistent across subgroups.

\subsection{Qualitative Analysis}
To address RQ4, we analyzed students' open-ended survey responses on peer review and generative AI use. One author conducted inductive thematic analysis, coding responses into recurring patterns and grouping them into higher-level themes; representative quotes are reported verbatim. Because coding was performed by a single rater, we treat the qualitative findings as illustrative insights rather than as inter-rater–validated categories.

\subsubsection{Peer Review for Reflective Learning:}
All 18 respondents indicated at least some benefit from peer review; we present the themes below.

\textbf{Exposure to diverse ideas and implementations.} Several students noted that reviewing peers’ work allowed them to ``have some awareness of others’ projects'' and to encounter ``concepts that went beyond our course’s scope.'' This aligns with prior research suggesting that peer review exposes students to multiple comparative cases, expanding their understanding of possible approaches~\cite{nicol2022internal}.

\textbf{Reflective comparison.} Many described comparing ``my strategies and tools to theirs'' and seeing ``a different perspective on the techniques I was using.'' Nicol~\cite{nicol2014rethinking} argues that peer review is particularly powerful because it activates internal feedback processes: when students apply criteria to peer work, they simultaneously refine their own internal standards of quality. Such evaluative judgement has been shown to promote metacognitive awareness and self-regulation~\cite{nicol2006formative,topping1998peer}.

\textbf{Creative inspiration.} Students characterized the experience as ``creatively helpful,'' ``inspiring,'' and ``interesting,'' noting that exposure to others’ work generated ideas they ``hadn't previously thought about.'' Prior work indicates that constructing feedback requires students to invoke and apply criteria explicitly, thereby deepening conceptual engagement beyond surface-level evaluation~\cite{nicol2014rethinking}.

\textbf{Opportunities for iterative improvement.} Finally, one student recommended conducting peer review earlier in the semester to allow more time to incorporate feedback. In this offering, peer feedback was scheduled during Project Milestone 2 (Week 11). In future offerings, we plan to move this activity to approximately Week 9 to better support iterative refinement.

Overall, students’ comments reflected that peer assessment functioned not merely as an evaluative exercise, but as a mechanism for reflective, iterative, and creative learning within an open-ended project environment.

\subsubsection{Student Use of Generative AI Tools:}


All 18 survey respondents (78\% of enrolled) reported using generative AI tools such as ChatGPT, Gemini, Claude, or NotebookLM. Asked for their primary use, 55.6\% ($n=10$) chose explaining concepts, 22.2\% ($n=4$) debugging code, and 22.2\% ($n=4$) writing code for projects. We inductively coded the accompanying open-ended descriptions, illustrated below.

\textbf{On-demand debugging.} 22.2\% of respondents used GenAI for debugging and resolving implementation errors (e.g., dependency conflicts, TypeErrors, library usage confusion). Rather than generating complete solutions, students described AI as an on-demand debugging assistant: ``I used ChatGPT to help me debug my code. I would research the concepts on the [inter]net first, and tried to follow examples to help me understand the concept. Once I wrote up the code and tried running the program, and would use Chat to help me debug errors.''

\textbf{Conceptual clarification.} 55.6\% of respondents used AI as a secondary explanatory channel, particularly for advanced topics such as homography, SIFT, convolutional layers, and model architectures: ``It was helpful for explaining confusing topics and giving a different explanation in a different way if I couldn't wrap my head around certain things.'' Another student described it as ``a very quick and easy way to clear up confusion and problems when I ran into them.''

\textbf{Code generation for project implementation.} 22.2\% of respondents primarily used AI to write project code, such as boilerplate or unfamiliar library syntax: ``I found it was great for generating convolutional layers when I was not up to speed with the different libraries like pytorch and keras.'' Students described keeping ownership of the learning itself: ``I used it for most of the repetitive tasks. I made sure that when it came to actually learning the stuff, I took time to actually understand the concepts.'' Others used it for tasks peripheral to the core vision work, such as ``CAD instructions and networking configurations to connect my Raspberry pi to wifi.''

\textbf{Study support.} Beyond these primary uses, several students used tools such as NotebookLM for review and quiz preparation, for example to ``input the class slides and my class notes into NotebookLM and use that to help me study for the quizzes.''

Overall, AI tools functioned as scaffolding within an open-ended pedagogical structure rather than as substitutes for independent reasoning. Our institution provides access to Google Gemini and related tools via an institutional license.

\section{Discussion}

\subsection{Professional Identity and Career Preparation}
Students entered this course citing career preparation and real-world relevance as primary motivations, and their reflections suggest the design met these: many named the final project the most meaningful component, valuing the chance to build a system ``from scratch,'' and several connected it to robotics or applied-AI goals. The public, demonstration-based presentation---mirroring research-lab and industry design reviews---extended the course beyond technical competence toward communication and external evaluation. Together, the self-reported gains and reflections suggest open-ended, demonstration-centered structures can support both conceptual growth and professional identity formation.

\subsection{Lessons Learned and Recommendations}
Student feedback also mentioned a tension between autonomy provided and scaffolding needed for their projects. Some students felt ``lost at the start'' during dense, technical topics (panorama stitching, backpropagation, model compression), and several noted that more detailed project grading rubrics would clarify expectations, underscoring the value of adaptive iteration for a first offering. We distill the following transferable recommendations:
\begin{itemize}
    \item \textbf{Scaffold early, open up later:} Provide structured low-level coding exercises and visual concept summaries before transitioning to exploratory independence.
    \item \textbf{Staged project ownership:} Introduce the open-ended project through graduated milestones rather than all at once.
    \item \textbf{Move peer review earlier:} We scheduled it at Milestone~2 (Week~11) and would move it to $\sim$Week~9 or earlier in the future to leave adequate time to act on feedback.
    \item \textbf{Use scalable, low-overhead mechanisms:} Asynchronous peer review via web forms, demonstration-based assessment (via parallel or poster sessions; or public blog posts) for larger cohorts, and generative AI framed as a citation-mandatory augmentative tool in course policy.
\end{itemize}

While run at a single liberal-arts institution ($N=18$ of the 23 enrolled), these components are structurally transferable; larger or graduate offerings would need added teaching support, clearer rubrics, and structured peer grouping, and could raise final-project expectations toward replication or benchmarking.

\section{Limitations and Future Work}

Our work has several limitations. First, the study was conducted at a single liberal-arts institution with a modest sample ($N=18$ of 23 enrolled), and subgroup analyses were underpowered, limiting generalizability. Second, learning gains are self-reported: the retrospective post-then-pre design reduces response-shift bias but remains perception-based rather than performance-based, and such designs can also inflate apparent gains, so the large effect sizes should be read as gains in confidence and self-efficacy rather than measured competence. Future work could triangulate self-reports with external evaluation of project artifacts or grades. Third, this was the course's first offering; several reflections pointed to evolving clarity, and longitudinal evaluation across iterations would better characterize its effects.

Future directions include comparing open-ended AI courses with more traditional structured models, examining longer-term outcomes such as internships and research engagement, and studying how generative AI usage patterns evolve across offerings.

\section{Conclusion}

In the era of widespread generative AI, traditional instruction centered on reproducing labeled solutions may be insufficient for preparing technically competent and ethically grounded computer scientists. This course explored an alternative: an ``unsupervised'' open-ended pedagogical model in which students designed individual computer vision systems, demonstrated their work publicly, engaged in structured peer assessment, and used generative AI as a documented augmentative tool. Quantitative results indicate significant gains in self-reported confidence across all six constructs. Qualitative reflections suggest that the project-based structure fostered professional identity development, creative exploration, and reflective comparison. At the same time, student feedback underscores the need for deliberate scaffolding and grading clarity in open-ended AI instruction. Rather than eliminating structure, effective implementation requires thoughtful calibration between autonomy and support. While conducted in a liberal arts context, the underlying design principles—participatory course refinement, open-ended system building, reflective peer evaluation, and responsible AI integration—offer a transferable framework for AI and computer vision education that can be useful in diverse institutional settings.

\section*{Acknowledgments}
We thank Prof. Sara Beery (MIT) and the other instructors of MIT's \emph{Advances in Computer Vision} course, whose lecture slides were used with permission, and the authors of the open-access ebook \emph{Foundations of Computer Vision}~\cite{foundationsCVbook}, whose materials greatly shaped this course. We are grateful to the students of CS366 at Colby Computer Science for their thoughtful
feedback to improve this course, and to the Henry Luce Foundation for its support.

\bibliography{sample-base}

\clearpage
\appendix

\clearpage
\appendix
\section*{Supplementary Material}

\section{Final Project Rubric and Peer-Review Prompts}

\begin{table*}[ht!]
\centering
\small
\caption{Final Project Rubric Used for Peer and Audience Evaluation}
\label{tab:project_rubric}
\begin{tabular}{p{0.17\linewidth} | p{0.25\linewidth} |p{0.25\linewidth} | p{0.27\linewidth}}
\hline
\textbf{Category} & \textbf{Developing (1)} & \textbf{Adequate (2)} & \textbf{Sophisticated (3)} \\
\hline

Imagination \& Originality 
& Shows limited use of imagination and originality. 
& Shows effort toward imaginative or original work.
& Demonstrates strong imagination and originality. \\
\hline
\rowcolor{gray!15}
Communication 
& Presentation does not effectively communicate ideas.
& Presentation shows effort towards communicating ideas clearly.
& Presentation effectively communicates ideas to the audience. \\
\hline
Technical Scope
& Demonstrates limited knowledge of course concepts.
& Demonstrates adequate knowledge of course concepts.
& Demonstrates strong technical knowledge and extends beyond course material. \\
\hline
\rowcolor{gray!15}
Real-World Impact
& Limited contribution to real-world application or problem.
& Potential to contribute but requires further development.
& Clear contribution to a real-world problem or application. \\

\hline
\end{tabular}
\end{table*}

The rubrics are presented in Table~\ref{tab:project_rubric}. Note that we use the same rubrics for collecting numeric votes from the audience of the final project demonstration and for peer review (1: Developing, 2
: Adequate, 3: Sophisticated). We then aggregate them for each of the four categories along with an overall rating (1-5) to recognize student efforts. We collected some additional data from the reviewers for providing constructive feedback to the project developers, which we outline below.

\subsection{Constructive Feedback}

\textit{Instructions}

\begin{itemize}
    \item Leave short constructive feedback for the following questions to help improve the work.
    \item Please remain professional and constructive in your feedback. 
    \item Use `this project' or `the developer' instead of directing your response using `you' (e.g., the project did..., the maker/developer/author tried...)
    \item Use bullet points to make it specific, yet concise.
    \item Provide actionable recommendations that the developer can use to improve their work.
\end{itemize}
\textbf{Strengths.} What are the strongest aspects of this project?\\
\textbf{Areas for Improvement.} What specific improvements would most strengthen the project?\\
\textbf{Clarity Suggestions.} What parts of the report/proposal were unclear or confusing?\\
\textbf{Technical Feedback.} What technical aspects (method, evaluation, results) could be improved or clarified with the time left before submission?\\
\textbf{Impact Suggestions.} Are there other applications, datasets, or extensions the developers might explore?\\
\textbf{Video Feedback.} What could make the video demo even more engaging or effective to communicate the work?


\begin{figure}[!ht]
\centering
    \includegraphics[width=.45\textwidth]{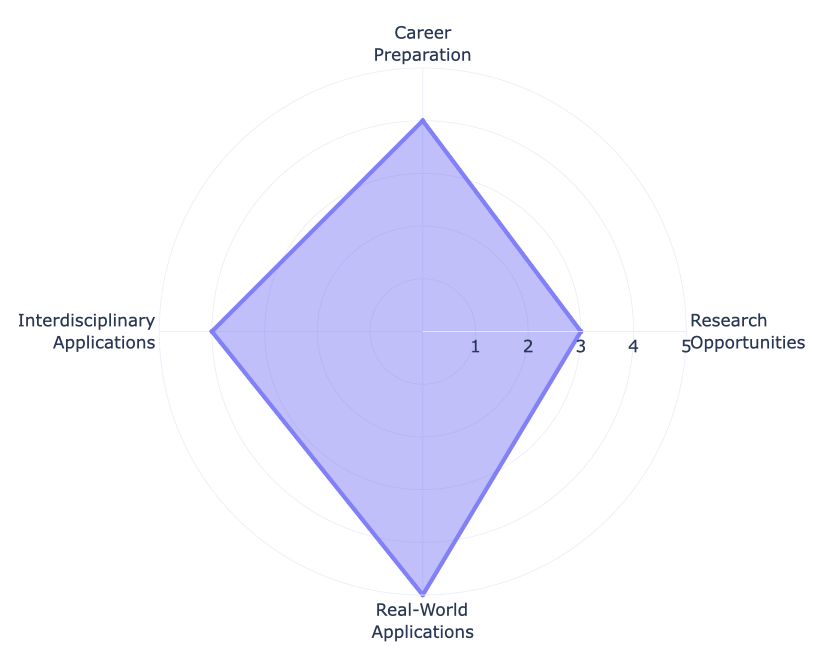}
    \caption{Radar plot showing median student preference ratings to pre survey items. We observed that students find it most important that course helps them in preparing for future career and gaining experience in real world applications. Interdisciplinary applications were also important to them with moderate interest in opportunities for research within the course.}
    \label{fig:pre_survey}
    \vspace{-8pt}
\end{figure}

\input{figures/cs366_items_constructs_full}

\end{document}

%% file: figures/cs366_items_constructs_full.tex
\begin{table*}[ht]
\centering
\small
\caption{Item-level retrospective Pre--Post gains grouped by the six AI literacy constructs. Pre and Post values are medians (from 5-point Likert). $p$ from Wilcoxon signed-rank tests on paired differences; $g$ is paired Hedges' $g$ on difference scores; Norm.\ Gain is mean normalized gain across students.}
\label{tab:item_level_by_construct_full}
\begin{tabular}{p{0.62\linewidth} c c c c c c}
\hline
\textbf{AI Literacy Construct \& Items (N = $18$)} & \textbf{N} & \textbf{Pre} & \textbf{Post} & \textbf{$p$} & \textbf{$g$} & \textbf{Norm.\ Gain} \\
\hline
\rowcolor{gray!15}
\textbf{Recognize} & 18 & 1.83 & 4.33 & \cellcolor{green!35}$<.001$ & 2.92 & 0.73 \\
\hline
\quad 1. Identify major computer vision tasks (classification, detection, segmentation) & 18 & 2 & 5 & \cellcolor{green!35}$<.001$ & 3.22 & 0.86 \\
\quad 2. Recognize when supervised vs. transfer vs. self-supervised learning is appropriate & 18 & 2 & 4 & \cellcolor{green!35}$<.001$ & 1.68 & 0.65 \\
\quad 3. Recognize when model compression (pruning, distillation, quantization) is needed for deployment & 18 & 1 & 4 & \cellcolor{green!35}$<.001$ & 2.1 & 0.64 \\
\hline
\rowcolor{gray!15}
\textbf{Know \& Understand}& 18 & 2 & 4.4 & \cellcolor{green!35}$<.001$ & 1.8 & 0.71 \\
\hline
\quad 4. Explain the steps of the ML workflow (data → preprocessing → modeling → evaluation) & 18 & 3 & 5 & \cellcolor{green!35}$<.001$ & 1.35 & 0.79 \\
\quad 5. Describe how convolutional neural networks extract features & 18 & 1.5 & 5 & \cellcolor{green!35}$<.001$ & 1.37 & 0.76 \\
\quad 6. Understand how different hyperparameters affect model behavior & 18 & 2 & 4 & \cellcolor{green!35}$<.001$ & 1.36 & 0.66 \\
\quad 7. Explain the difference between supervised, transfer, and self-supervised learning & 18 & 2 & 4 & \cellcolor{green!35}$<.001$ & 1.58 & 0.7 \\
\quad 8. Understand how compression techniques conceptually reduce model size or compute cost & 18 & 1 & 4 & \cellcolor{green!35}$<.001$ & 1.99 & 0.62 \\
\hline
\rowcolor{gray!15}
\textbf{Use \& Apply} & 18 & 1.9 & 4.1 & \cellcolor{green!35}$<.001$ & 1.8 & 0.66 \\
\hline
\quad 9. Load, preprocess and visualize image datasets using OpenCV library & 18 & 2 & 4.5 & \cellcolor{green!35}$<.001$ & 1.34 & 0.7 \\
\quad 10. Train an image classification model using scikit-learn or a deep learning library (e.g., PyTorch/Keras/TensorFlow) & 18 & 2 & 4 & \cellcolor{green!35}$<.001$ & 1.58 & 0.73 \\
\quad 11. Interpret learning curves (loss, accuracy) to diagnose model issues & 18 & 3 & 4 & \cellcolor{green!20}0.001 & 1.28 & 0.63 \\
\quad 12. Apply transfer learning or self-supervised models to a new dataset & 18 & 2 & 4 & \cellcolor{green!35}$<.001$ & 1.78 & 0.69 \\
\quad 13. Estimate compute, memory, or energy costs for model training and inference & 18 & 1.5 & 4 & \cellcolor{green!35}$<.001$ & 1.76 & 0.58 \\
\hline
\rowcolor{gray!15}
\textbf{Evaluate} & 18 & 2.2 & 4.1 & \cellcolor{green!35}$<.001$ & 1.7 & 0.61 \\
\hline
\quad 14. Choose appropriate performance metrics (accuracy, F1, IoU) appropriate for a computer vision task & 18 & 1 & 4 & \cellcolor{green!35}$<.001$ & 1.53 & 0.65 \\
\quad 15. Interpret model errors using confusion matrices or visually inspecting misclassified examples & 18 & 2 & 4 & \cellcolor{green!35}$<.001$ & 1.29 & 0.62 \\
\quad 16. Diagnose model overfitting and underfitting issues visually using plots & 18 & 3 & 5 & \cellcolor{green!20}$0.001$ & 1.09 & 0.68 \\
\quad 17. Compare different learning paradigms based on performance & 18 & 2 & 4 & \cellcolor{green!35}$<.001$ & 1.88 & 0.64 \\
\quad 18. Evaluate trade-offs between accuracy, compute cost, and environmental impact & 18 & 2 & 4 & \cellcolor{green!35}$<.001$ & 1.38 & 0.54 \\
\hline
\rowcolor{gray!15}
\textbf{Create} & 18 & 1.33 & 4 & \cellcolor{green!35}$<.001$ & 2.47 & 0.65 \\
\hline
\quad 19. Design an end-to-end computer vision workflow for an open-ended problem & 18 & 1 & 4 & \cellcolor{green!45}$<.001$ & 2.43 & 0.69 \\
\quad 20. Select and implement modifications to improve a model's performance or efficiency & 18 & 2 & 4 & \cellcolor{green!35}$<.001$ & 1.79 & 0.69 \\
\quad 21. Build and assess compressed models for deployment constraints & 18 & 1 & 3.5 & \cellcolor{green!35}$<.001$ & 1.99 & 0.56 \\
\hline
\rowcolor{gray!15}
\textbf{Navigate Ethically} & 18 & 2.17 & 4.5 & \cellcolor{green!35}$<.001$ & 1.35 & 0.68 \\
\hline
\quad 22. Identify ethical risks in computer vision deployments (privacy, surveillance) & 18 & 2.5 & 4 & \cellcolor{green!35}$<.001$ & 1.35 & 0.72 \\
\quad 23. Explain how dataset composition can introduce bias and fairness issues, and cause harm & 18 & 3 & 4.5 & \cellcolor{green!35}$<.001$ & 1.34 & 0.72 \\
\quad 24. Communicate societal and environmental impacts of CV models to a general audience & 18 & 2 & 4 & \cellcolor{green!35}$<.001$ & 1.18 & 0.61 \\
\hline
\rowcolor{gray!15}
\textbf{Overall} & 18 & 1.92 & 4.21 & \cellcolor{green!35}$<.001$ & 2.13 & 0.68 \\
\hline
\end{tabular}
\end{table*}